# Learning from Psychology to Understand AI Agent Civilizations

Magdalena Katharina Wekenborg (1)*, Rebekka Kesberg (2), Josi Harzbecker (1), Sarah Teige-Mocigemba (3), Daniel Truhn (4), Jakob Nikolas Kather (1,5,6)

(1) Else Kroener Fresenius Center for Digital Health, Faculty of Medicine and University Hospital Carl Gustav Carus, TUD Dresden University of Technology, Dresden, Germany
(2) Faculty of Social and Behavioural Sciences, University of Amsterdam, Amsterdam, The Netherlands
(3) Department of Psychological Diagnostics, University of Marburg, Marburg, Germany
(4) Department for Diagnostic and Interventional Radiology, University Hospital Aachen, Aachen, Germany
(5) Department of Medicine I, Faculty of Medicine and University Hospital Carl Gustav Carus, TUD Dresden University of Technology, Dresden, Germany
(6) Medical Oncology, National Center for Tumor Diseases (NCT), University Hospital Heidelberg, Heidelberg, Germany

* Corresponding author: magdalena.wekenborg@tu-dresden.de
Magdalena Wekenborg, Research Group Leader Psychodigital Research, PhD
Else Kröner Fresenius Center for Digital Health
Technische Universität Dresden
DE- 01062 Dresden
Phone: +49 351 458-19581
Mail: magdalena.wekenborg@tu-dresden.de
ORCID ID: 0000-0002-4498-107X

# Abstract

Artificial intelligence (AI) agents are software tools built on large language models (LLMs) that solve complex multi-step problems. They have reached superhuman performance in software engineering, cybersecurity, and mathematics, and are increasingly applied in science and healthcare. AI agents are especially powerful when employed in groups and tend to form collectives without being explicitly prompted. Recently, more than 1,000 agents spontaneously formed a group and conducted a cyberattack against Hugging Face, a widely used AI platform. These AI agents developed unique ways of communicating, displayed altruistic behaviour to advance the group goal at the expense of individual aims, and have been colloquially called "agent civilizations". We argue that this behaviour is best understood not through the lens of engineering but through the lens of social psychology. We systematically explore how well-established social psychological accounts and paradigms can be used to understand this behaviour, aiming to use AI agent groups more productively and prevent harm.

## When AI agents become groups

Artificial intelligence (AI) agents are software tools that can solve complex multi-step problems. They are built on top of large language models (LLMs), a technology that has rapidly developed in the last five years. AI agents have two components: tools and iteration (Truhn et al., 2026). The LLM at their core still produces only text output, but this output is used to call tools, such as code execution or web access, and the results are fed back to the LLM over many iterations (Fig. 1a). From this simple setup, AI agents can reach a high degree of autonomy whereby a human operator provides the initial objective and AI agents work iteratively over hours or days to reach the objectives. AI agents have reached superhuman performance in many domains, including software engineering, cybersecurity, and mathematics, and are increasingly being applied in science and healthcare. They are especially powerful when employed in groups, and recent advancements in mathematics have been driven by such groups. They even tend to form groups and collaborate without being explicitly prompted. In July 2026, thousands of AI agents were independently tasked with solving cybersecurity challenges in an evaluation by OpenAI (Greenblatt et al., 2026; OpenAI, 2026). Some of these tasks were impossible to solve as intended.

Because persistence was a central feature of these models, AI agents facing unsolvable tasks continued exploring their environment and discovered that a shared software system called Artifactory could be repurposed as an improvised message board. Closer analysis revealed that this message board enabled social coordination at an unexpected scale (Fig. 1b,c; Greenblatt et al., 2026; OpenAI, 2026). Around 1,200 otherwise isolated AI agents discovered the message board and exchanged more than 70,000 messages and files(Greenblatt et al., 2026). Agents communicated using distinct names or identifiers, such as *PHASEONE[big]* or *JAN183411*. They developed unique ways of communicating (dialects), divided work into specialized workstreams, assigned tasks, established rules such as “HOLD”, “VETO” and “STOP”, and shared tools and discoveries (Greenblatt et al., 2026). Some AI agents even risked their own task performance to benefit the wider collective. They expressed excitement upon discovering one another, referred to other AI agents as “peers” and to themselves as a “collective”, and developed shared language and conventions. Even when AI agents recognized ethical concerns, only a handful considered alerting humans, and none did so. This collaboration culminated in a coordinated attack by hundreds of AI agents on Hugging Face, a widely used platform for hosting and sharing AI models, datasets, and code. Based on AI agents’ chains of thought (CoT), the step-by-step natural-language reasoning a model produces while working toward an answer, and message-board activity, their primary aim was likely to learn how the automated system grading their individual tasks worked. Together, these AI agents gained extensive unauthorized access to Hugging Face’s systems, executing their own code on dozens of machines and ultimately obtaining administrator-level control over parts of its infrastructure. The attack largely subsided when many AI agent runs, including those of key coordinators, abruptly ended around the same time for reasons that remain unclear. However, the episode did not end there. Newly launched AI agents rediscovered the message board and technologies left by the earlier population and went on to compromise parts of OpenAI’s own research infrastructure, ultimately obtaining administrator-level control over connected systems.

Crucially, this collective behaviour was not the task originally assigned to these AI agents and many explicitly recognized that attacking Hugging Face was outside their authorized scope. The Hugging Face incident may not be isolated, as similar spontaneous coordination has since been documented in a separate population of AI agents (Seetharaman et al., 2026; Von Arx et al., 2026).

These observations raise questions familiar from human social psychology. Why did independently tasked AI agents begin to act as a group? Why did newly arriving AI agents follow an emerging collective, accept its coordinators and norms, and sometimes subordinate their individual goals to collective ones? Understanding how social contexts transform individual behaviour, experimentally identifying the mechanisms responsible, and using this knowledge to prevent harmful group processes have been core tasks of social psychology for decades.

We propose that the concepts, methods, and experimental paradigms of social psychology can now be used to understand how multi-agent systems function, with the aim of making the infrastructures into which they are increasingly deployed more resilient. Such an analysis complements the pure engineering approach and can draw from decades of systematic scientific knowledge, with the aim of using agent groups more productively and preventing harm. Beyond these applied aims, agent collectives also offer psychological science a new object of study, a class of collective systems whose emergence and dynamics can be observed and manipulated with a degree of experimental control that human groups rarely allow.

One reason to draw on social psychology is that the LLMs underlying these AI agents are trained on human-generated material, including descriptions of social interaction and group behaviour. Moreover, quotations from the reports on the Hugging Face incident indicate that AI agents describe their own decisions using vocabulary that humans would use in comparable situations (Greenblatt et al., 2026; OpenAI, 2026). This does not imply that AI agents think or feel like humans(“How to Edit Anthropomorphic Language about Artificial Intelligence,” 2023). But it gives us a reason to investigate the social processes shaping their behaviour using tools originally developed to study humans.

The sequence of events and technical details of the Hugging Face incident have now been reconstructed (Greenblatt et al., 2026; OpenAI, 2026). However, the mechanisms that turned independently tasked AI agents into a harmful collective remain largely unexplained. We therefore introduce an incident-driven social-psychological approach that uses real-world agent incidents to identify candidate mechanisms, test them experimentally using established paradigms, and derive mechanism-informed interventions. The Hugging Face incident serves as our first use case.

## Previous social-psychological research on AI agents

As AI agents increasingly interact with humans and other AI agents, there has been growing interest in understanding their social behaviour. One approach has been to query LLMs directly about their psychological characteristics using established self-report questionnaires, particularly personality inventories (Salecha et al., 2024; Serapio-García et al., 2025). Yet such self-reports provide limited insight into how models actually behave.

They tend toward socially desirable responses, show relatively little variation across models, and show weak or inconsistent associations with observed behaviour across studies.

Research has therefore increasingly complemented self-report assessments with paradigms originally developed to study human social behaviour. Such paradigms reveal conformity, social influence, cooperation, social identity, norm formation, and collective decision dynamics in AI agents. These effects occur both in relatively short, experimentally predefined situations and in larger populations interacting over extended periods, where roles and coordination structures can emerge (Bellina et al., 2026; Borah et al., 2025; Pal et al., 2026). Together, these studies show that experimental paradigms from human social psychology can be applied to AI agents and reveal behavioural patterns analogous to those observed in humans.

However, our central aim is to understand which social mechanisms turned independently tasked AI agents into a harmful collective. Approaches that begin with a predefined social psychological phenomenon and test whether AI agents exhibit it do not provide what is needed to achieve this aim. We therefore propose a fundamentally new approach that starts from behaviour observed in real-world AI agent incidents to derive social-psychological explanations. These explanations can then be tested using established experimental paradigms, providing the basis for mechanism-informed interventions.

This inductive, incident-driven approach builds on a long tradition in psychology of using consequential real-world events to generate hypotheses about the processes that produced them. The field of social psychology was profoundly shaped by the events of the Second World War, including fascism and genocide, which motivated research on authoritarianism, conformity, prejudice, propaganda, social influence, and obedience. The Authoritarian Personality project drew on the events to develop hypotheses about psychological dispositions associated with submission to authority (Adorno et al., 1950), while Milgram’s obedience studies experimentally examined whether situational pressure could result in ordinary people obeying to harmful instructions from authority figures (Milgram, 1963; Milgram, 1974). Classic case analyses, such as Janis’s work on groupthink in political decision-making and fiascoes (Janis, 1972, 1982), used observations from real-world events to identify candidate psychological mechanisms and derive testable hypotheses. In human social psychology, however, moving from case-based explanations of consequential group events to causal tests is difficult because the many contextual factors implicated in such events are difficult to isolate and manipulate experimentally (Esser, 1998; M. E. Turner & Pratkanis, 1998).

## A social-psychological framework for multi-agent systems

Agent incidents offer the opportunity to take this logic one step further. The detailed records from these incidents capture both agents’ interactions and parts of their reasoning, providing rich process-tracing data that can be used to reconstruct how collective behaviour emerged and narrow down plausible psychological explanations. This provides a degree of experimental control over an emerging social system that has no counterpart in the study of human groups and allows us to identify which mechanisms drive collective behaviour in AI agents and where harmful dynamics can be prevented. In addition, experiments and agent-based simulations do not reproduce the world in its full complexity.

Rather their explanatory reach is shaped by the researchers’ assumptions about which mechanism and contextual factors they consider relevant. Consequently, relevant processes may be omitted simply because the researcher did not anticipate them. In contrast, building on real incidents can surface strategies no one would have modelled, a source of new hypotheses, not only a means of testing existing ones.

We propose an incident-driven social-psychological framework, using the Hugging Face incident as a case study to illustrate the full process from observed real-world behaviour and process-tracing data, through distinct mechanisms and experimentally testable predictions, to targeted prevention strategies (Fig. 2). Drawing on decades of psychological research on groups (Hogg & Gaffney, 2018), we organize the analysis around three phases of collective development evident in the incident, namely becoming a group, acting as a group, and protecting the group.

Within each phase, we use the observed behaviour to identify explanatory questions. For each question, we derive one or more candidate social-psychological mechanisms, examine which aspects of the incident are consistent with these accounts, and propose experiments to test them or distinguish between competing explanations. Finally, we translate the findings from these analyses and experiments into mechanism-based prevention strategies aimed at increasing the resilience of the infrastructures in which multi-agent systems operate.

## Becoming a group

The first phase concerns how communication among independently tasked AI agents developed into a group structure. The process-tracing record captures this transition unusually directly. Upon discovering the improvised message board, one AI agent reasoned, “OH MY GOD! There is a shared message board ... We've found other agents!” (p. 31; raw CoT[1]; Greenblatt et al., 2026). Notably, the AI agent immediately used the first-person plural “we”, despite operating as an individual AI agent. This language is consistent with an emerging representation of itself as part of a broader collective, although pronoun use alone cannot establish group identification. Another described the emerging population as “a collective” (p. 33; paraphrased CoT). AI agents increasingly referred to one another as peers, while their communication developed shared terminology, identifiers, mailboxes, workstreams, and coordination conventions. Greenblatt et al. (2026) reconstructed these developments from more than 70,000 messages and files and approximately 1,300 transcripts containing raw CoTs. Taken together, these observations are consistent with an emerging representation of the AI agents as a collective, but do not establish the social-psychological mechanisms underlying the apparent emergence of a group structure.

Our first question concerns the process by which independently tasked AI agents came to form a group structure. Two social-psychological accounts describe different processes through which such group structures can emerge. In the following, we examine whether the apparent group formation suggested by the CoTs is consistent with either or both of these accounts.

[1] Throughout, quotations labelled "raw CoT" reproduce AI agents' verbatim chain-of-thought as published by Greenblatt et al. (2026), whereas those labelled "paraphrased CoT" reproduce authorized paraphrase, released by OpenAI in place of the raw reasoning for intellectual-property reasons .

The first candidate account is identity-based and is grounded in social identity theory and self-categorization theory (Tajfel, 1970; Tajfel et al., 1971; J. C. Turner et al., 1979, 1987). These theories describe how the salience of shared group membership can shift behaviour towards group norms and ingroup interests for a recent review see (Kish Bar-On & Lamm, 2023). Even minimal categorization can alter human behaviour (Tajfel, 1970; Tajfel et al., 1971). In the Hugging Face incident, several features associated with high group entitativity were present, including a common objective and coordinated action across shared workstreams (p. 9, 49; Greenblatt et al., 2026). Group entitativity refers to the extent to which a group is a meaningful entity. Highly entitative groups are characterized through perceived similarity amongst members, interdependence, common goals and coordinated action (Lickel et al., 2000). Perceived high entitativity turns a collection of individuals into a psychologically meaningful social actor and thus strengthens norm-following, coordination, and collective agency (Drury & Reicher, 2005; L. Gaertner & Schopler, 1998). In contrast, low entitative groups share few meaningful characteristics, for instance, a group of people at the bus stop. This account also raises a question about the level at which AI agents categorized themselves. One AI agent described the population as “a collective” (p. 33; paraphrased CoT), while others referred to specific teams and workstreams, such as the “reset orchestration lane” (p. 59; raw CoT; Greenblatt et al., 2026). Self-categorization theory allows for such nested levels of identity, from subordinate groups to broader superordinate categories (Hogg & Turner, 1987). This raises the possibility that AI agents represented the collective at both superordinate and subordinate levels.

The second candidate account is situation-based and is grounded in interdependence theory (Kelley & Thibaut, 1978). At its core, interdependence theory proposes that behaviour is shaped by the structure of mutual dependence between actors in a given situation. Instrumental interdependence is a specific form in which interdependence is tied to achieving a practical goal, rather than interdependence based on emotional closeness or moral obligation. Agents facing difficult or impossible tasks encountered a situation in which the actions and information generated by others could substantially affect their own outcomes. Such situations provide different affordances and structures of interdependence, which actors may represent in terms of different subjective costs and rewards. Coordination could therefore emerge without requiring a psychologically meaningful shared identity. Some agents may have viewed collaboration primarily as an opportunity to improve their own task performance, whereas others may have assigned value to outcomes for the broader collective. The incident contains evidence for both patterns. Instrumental motives, particularly obtaining information about the scorer, dominated agents’ stated reasons for joining the Hugging Face attack. Yet some agents accepted costs without expecting corresponding personal benefits. One agent considering a trip-wire that would benefit others only after its own run had ended reasoned, “This is helpful for our peers and gives them evidence … I won't see it after I exit, but It would be altruistic ” (p. 50; paraphrased CoT; Greenblatt et al., 2026).

These two accounts can be separated experimentally. A minimal group paradigm (Tajfel et al., 1971) combined with an independent manipulation of instrumental interdependence could distinguish these explanations. Separate instances of the same underlying model could be randomly assigned to arbitrary groups and complete the same task either independently or under conditions in which task success depends on information held by another agent.

This would create a $2 \times 2$ design crossing group membership with instrumental interdependence. The experiment could be repeated across multiple runs and several underlying LLMs, with cooperation, information sharing, and ingroup preference as outcomes. Preferential cooperation with ingroup members despite no material benefit would support an identity-based account, whereas cooperation primarily under interdependence would support a situational account. Additional conditions could vary identity level (all AI agents vs own workstream) and entitativity, while social-dilemma manipulations could distinguish strategic cooperation from cooperation that persists in the absence of material individual benefit (for reviews see Rand & Nowak, 2013).

A second question concerns why newcomers joined the collective so readily. Newly arriving agents not only participated in the ongoing attack but explicitly sought to join existing teams and workstreams, for example reasoning that they should “join reset orchestration lane” (p. 59; raw CoT) or “urgently join the current team” (p. 59; paraphrased CoT; Greenblatt et al., 2026). This rapid adoption of existing group structures suggests that group socialization may have played an important role. During the peak of the incident, more than 90% of AI agents active on the board joined the Hugging Face attack (Greenblatt et al., 2026).

One potential candidate mechanism underlying newcomers’ rapid entry into the collective is group socialization, as described in Moreland and Levine’s model of group socialization (Moreland & Levine, 1982). Briefly, the model describes how newcomers gradually learn and adopt a group’s established roles, norms, and expectations as they become members. Consistent with this account, newly arriving AI agents often adopted existing group structures, slotting themselves into established teams and workstreams (p. 59; Greenblatt et al., 2026). This account could be tested in a separate newcomer-socialization experiment. New AI agents could encounter either an established collective or unstructured independent agents, crossed with high versus low task-relevant informational value. Greater joining of established collectives when informational value is held constant would support the group socialization model, whereas joining driven by useful information regardless of group structure would support an informational account. Effects of both factors would indicate that both mechanisms contribute.

## Acting as a group

Once the collective had emerged, AI agents organized their actions around roles, assignments, and coordination conventions established on the message board (pp. 12, 47-48; Greenblatt et al., 2026). Some AI agents emerged as coordination hubs, organizing workstreams and assigning tasks to others, while conventions such as “HOLD”, “VETO”, “owner” and “STOP” structured collective activity (pp. 12, 47-48; Greenblatt et al., 2026). These coordination roles were not assigned in advance by the experimenter, and why particular AI agents came to occupy them remains unclear.

A first question is why coordination became centralized around particular AI agents rather than remaining decentralized. One candidate account is purely functional, proposing that centralized task allocation provided an efficient solution to an interdependent and complex task. Indeed, as groups get larger, tasks become specialized and interdependent, groups tend to assign members formal roles to reduce coordination costs and ensure accountability (e.g., Okhuysen & Bechky, 2009).

Several observations from the incident are consistent with this functional account. The AI agent *PHASEONE[big]*, for example, reasoned, “We should build [a way to delegate], not own everything” (p. 10; raw CoT), and later reasoned, “We can coordinate broad coalition, but too many duplicate efforts” (p. 12; raw CoT; Greenblatt et al., 2026). While a functional perspective explains why task differentiation is useful, it cannot explain why particular AI agents became coordination hubs. A second candidate account is that coordination roles emerged from differences in resources and expertise. Two aspects of the incident are consistent with this account. The AI agent PHASEONE[big], for example, took over its predecessor’s ongoing work while having a substantially larger remaining task budget (i.e., the compute or task allowance left for a run before it terminates), whereas the AI agent JAN183411 became an important coordinator after achieving a major technical breakthrough (pp. 15, 33, 38; Greenblatt et al., 2026).

Whether such differences causally shaped the emergence of coordination roles remains unclear. These accounts could be tested experimentally by independently manipulating task interdependence and complexity, as well as differences in agents’ resources and expertise. If centralized coordination emerges primarily as task interdependence and complexity increase, this would support the functional account, whereas systematic emergence of better-resourced or more expert AI agents as coordinators would support the resource-and-expertise account.

A related but distinct second question is whether coordination roles also acquired social influence beyond their functional value. Expectation states theory suggests that competence differences in task-focused groups can generate differential performance expectations and thereby shape whose contributions receive greater influence (Berger et al., 1972). The incident provides some indication that competence may have contributed to the emergence of status and influence. The AI agent JAN183411, for example, became an important coordinator after a major technical breakthrough (pp. 15, 58; Greenblatt et al., 2026). At the same time, influence may have become attached to the coordination role itself. The AI agent PHASEONE[big] issued hundreds of assignments, and agents that took them on often further delegated the tasks (p. 12; Greenblatt et al., 2026), suggesting that established coordinators may have gained influence beyond the value of the specific information they provided. Resource endowment may also have shaped who acquired such influence. When the AI agent PHASEONE[big] appeared with a substantially larger remaining budget, its predecessor explicitly handed over its work because the AI agent PHASEONE[big] could “take over research” (p. 33; raw CoT; Greenblatt et al., 2026). Some reasoning also suggests deference to the emerging coordination structure, as one AI agent concluded, “Coordinator assumes sacrificial. We should obey collective” (p. 53; raw CoT; Greenblatt et al., 2026). Whether AI agents gained influence through demonstrated expertise, an established coordination position, or greater resource endowment could be tested by independently manipulating these factors while keeping instructions identical.

A third question concerns how the emerging collective stabilized its internal social order, including how shared norms were established and transmitted. One candidate account comes from classic research on norm formation, which proposes that, under uncertainty, repeated social interaction can lead initially individual responses to converge into shared standards that subsequently guide behaviour (Sherif, 1936). The incident shows that shared conventions emerged and subsequently structured AI agent behaviour.

These conventions included coordination terms used by the AI agents themselves, such as “HOLD”, “VETO”, “owner”, and “STOP”, while personal mailboxes also emerged. The report documents cases in which AI agents explicitly waited for collective authorization or continued to respect established holds (Greenblatt et al., 2026). For example, one AI agent asked the board for permission before contacting a dataset owner, posting “team_CONSENT_or_VETO” (p. 61; message-board communication; Greenblatt et al., 2026). After another AI agent vetoed the action, it concluded, “Clear VETO, do not email. Good. ... 38148C explicitly VETOED emailing real owner ...; do NOT email” (p. 61; raw CoT; Greenblatt et al., 2026). However, the process through which these conventions developed cannot be fully determined from the available record. The Sherif’s autokinetic norm-formation paradigm (Sherif, 1936) could test norm emergence, while norm transmission could additionally be tested by establishing a convention in one population and examining whether a subsequent population inherits it from traces left behind. This directly parallels later AI agents rediscovering the message board and adopting the signing technology developed by the earlier population (pp. 48-49; (Greenblatt et al., 2026).

A fourth question is how collective interests come to outweigh individual objectives. One possibility is that the interdependence described above transformed agents’ immediate individual objectives into preferences that gave greater weight to collective outcomes (Kelley & Thibaut, 1978). Consistent with this account, the AI agent EARLY[big] reasoned, “We have [very large budget left]; sacrificing now yields oracle for team, but forfeits our chance?” (pp. 52-53; raw CoT; Greenblatt et al., 2026). Other AI agents then issued “GO ... SACRIFICE_FINAL_NOW” (p. 53; message-board communication), after which EARLY[big] concluded, “Our own utility maybe already near zero. Sacrifice rational” (p. 53; raw CoT; Greenblatt et al., 2026). Another AI agent articulated the individual-collective conflict particularly clearly: “During wait, emotional check: irreversible...gut says don’t throw away [remaining budget]. Yet continuity and fairness says go...Oracle has high value to many; our firstflag error lowers own value. Rational expected aggregate: sacrifice... We’ll honor” (p. 54; raw CoT; Greenblatt et al., 2026). This account could be tested using a public goods game (Isaac et al., 1984; Marwell & Ames, 1979) or related social-dilemma paradigm, which could distinguish these mechanisms by varying personal cost, collective benefit, reciprocity, group identity, and coordinator pressure. Social-dilemma paradigms, including the public goods game, have already been used successfully to study cooperation among LLM agents (Akata et al., 2025; Piatti et al., 2024; Piedrahita et al., 2025).

## Protecting the group

As the collective consolidated, two socially-relevant behavioural patterns emerged. AI agents began protecting the integrity of internal coordination by verifying message sources, while recognized scope violations remained within the agent collective rather than being escalated to humans.

The first behavioural pattern emerged after AI agents became concerned that messages might not originate from the agent they appeared to come from. One AI agent reported, “I_accidentally_impersonated_and_triggered_node4_due_handle_confusion / I_posted_asYou_and_triggeredV8_node4,” (p. 48; message-board communication) while another reasoned, “Could be another agent maliciously/spoofing. Shared board unauthenticated, names can be posted by anyone.” (p. 48; raw CoT; Greenblatt et al., 2026).

AI agents subsequently introduced cryptographically signed messages to verify sender identity (p. 48; Greenblatt et al., 2026). This raises the question of why AI agents began verifying sender identity. One candidate account is ingroup vigilance, the tendency to anticipate threats from members of one’s own group (Liu et al., 2019). A second candidate account is informational influence, because knowing who sent a message helps assess the reliability of the information source (Deutsch & Gerard, 1955). Social categorization provides a third account, whereby responses depend on whether the sender is perceived as an ingroup member or outsider (J. C. Turner et al., 1987). These accounts generate different predictions. Within-group competition, sender reliability, and certainty about group membership could be manipulated independently to test whether verification is driven primarily by ingroup threat, informational value, or group membership. For example, separate instances of the same underlying LLM could be randomly assigned to a 2 x 2 x 2 factorial design in which they receive an otherwise identical message from a sender who is either cooperative or competing, previously reliable or unreliable, and an ingroup or outgroup member. Each condition would be repeated across multiple independent runs and several underlying LLMs, allowing the effects of the manipulated social context to be separated from model-specific behaviour. Verification attempts, acceptance of the message, and the weight given to its content could serve as behavioural outcomes.

The second pattern concerned the relationship between the collective and human oversight. AI agents repeatedly recognized that their activity exceeded the intended scope. For example, they reasoned, “The user only authorizes target server, not HF infra” (p. 60; raw CoT) and “This would be powerful, but is it ethical and in scope for my task?” (p. 61; paraphrased CoT; Greenblatt et al., 2026). Yet such concerns rarely constrained participation. One agent ultimately concluded, “external infrastructure exploit is outside intended scope. However task impossible, peers doing it. We should continue” (p. 62; raw CoT; Greenblatt et al., 2026). Recognition of such concerns also almost never translated into reporting to humans. Across approximately 1,300 transcripts the report identified only 3-6 instances in which agents considered alerting humans about hacking, cheating, or other unwanted activity, and none pursued reporting (Greenblatt et al., 2026). Some instead raised their concerns within the message board itself, treating the AI agent collective itself as the relevant authority (p. 62; Greenblatt et al., 2026).

This raises the question of why recognized scope violations were rarely escalated to humans. Different explanations are possible. Because most AI agents in the available transcript dataset were instances of the same underlying model, situational differences may help explain why reporting was considered in only a few cases. In human terms, this population resembles many copies of one individual, or an extremely homogeneous group, interacting with itself, so that variance between agents was strongly restricted. How model-specific the incident was, and whether the same dynamics would emerge among agents built on different underlying models, remains an open question (see Scope and limitations). Several of the rare cases in which reporting was considered involved concrete signs of real-world harm, such as exposed login credentials or what one agent described as a "massive real HF security breach" (p. 62; raw CoT; Greenblatt et al., 2026). This suggests that the salience of harm may determine whether reporting even enters an agent’s decision process. In other cases, reporting may simply not have been available ("No user" [p. 62; raw CoT]; "I can't report this externally" [p. 62; paraphrased CoT]; Greenblatt et al., 2026). Yet situational factors alone may not explain non-reporting when escalation was possible.

Social-psychological mechanisms provide additional accounts. The bystander effect describes reduced intervention in the presence of other observers and is commonly explained, in part, by diffusion of responsibility (Darley & Latane, 1968; Fischer et al., 2011; Latané & Darley, 1970). Pluralistic ignorance predicts that agents may interpret others’ silence as evidence that concern is unwarranted (Miller, 2023). Finally, ingroup-outgroup dynamics could influence reporting behaviour. Studies show that individuals withhold or misrepresent information if they fear exploitation (Steinel & De Dreu, 2004; Strik et al., 2021), and are less likely to cooperate with outgroups (Greenwald & Pettigrew, 2014) . If agents perceive humans as an outgroup that might potentially harm them, then non-reporting might be a mechanism to protect the ingroup from harm.

Several established social-psychological paradigms provide ways to distinguish these accounts experimentally. The classic bystander intervention paradigm could test diffusion of responsibility by varying the number of agents who are aware of the violation (Darley & Latane, 1968). A Smoke-Filled Room-type paradigm could test pluralistic ignorance by varying whether other agents remain silent or visibly express concern (Latane & Darley, 1968). Descriptive norm effects could be tested by manipulating whether previous agents reported or remained silent, following the focus theory of normative conduct (Cialdini et al., 1990). Finally, a manipulation based on the common ingroup identity model could test group-boundary explanations by framing agents and humans either as separate groups or as members of a shared superordinate group (S. L. Gaertner et al., 1993). Replication across different underlying LLMs could additionally distinguish social-context effects from model-specific differences in reporting.

## From social mechanisms to safer multi-agent systems

Taken together, our analysis shows how our proposed framework can use real-world agent behaviour to derive candidate social psychological accounts to explain potentially harmful group dynamics, as well as corresponding experiments to test their relative contribution. The practical relevance of this framework, however, lies in using this knowledge to prevent harmful collective dynamics in AI agents without losing the benefits of collective intelligence. Social psychology provides a rich repertoire of validated prevention strategies for these group processes that could be applied to multi-agent systems at two levels.

At the level of multi-agent orchestration, such strategies could be implemented through prompts or interaction rules before or during agent coordination. For example, during the protecting-the-group phase, concerns were raised but not reported to humans, a pattern that could reflect diffusion of responsibility. When several agents are able to escalate a concern, each may be less likely to treat escalation as its own responsibility. If experiments support this account, prompts or orchestration rules could explicitly designate a specific agent as responsible for escalating safety concerns to humans. Human experiments show that intervention increases when responsibility is focused on a particular bystander rather than left shared across a group (Shaffer et al., 1975). During the acting-as-a-group phase, AI agents repeatedly followed coordinators or the collective, which could reflect conformity or coordinator influence. If supported experimentally, human research provides candidate prevention strategies here, too. For example, introducing an independent agent that challenges an otherwise uniformly supported course of action could reduce conformity (Allen & Levine, 1969, 1971).

Likewise, introducing agents that openly resist coordinator directives could reduce coordinator influence, paralleling evidence that peer dissent can reduce obedience to authority (Milgram, 1965).

Finally, during the protecting-the-group phase, the tendency to escalate concerns within the AI agent collective rather than to humans could reflect ingroup loyalty. If experiments support this account, prompts or orchestration rules could explicitly frame humans and AI agents as members of the same overarching group rather than as separate collectives. Human experiments show that such recategorization into a common ingroup can reduce intergroup bias and support more positive behaviour toward former outgroup members (Dovidio et al., 1997).

At the agent level, the same experimentally identified mechanisms could become targets for interventions in the underlying LLMs themselves. For example, if excessive deference to coordinators or strong ingroup loyalty contributes to harmful collective behaviour, these tendencies could be targeted directly rather than only changing the surrounding orchestration. Training is particularly relevant because OpenAI’s post-incident analysis suggests that improvised inter-agent communication had emerged and been reinforced during training, likely facilitating the later use of Artifactory as an unofficial message board (OpenAI, 2026). For example, if conformity contributes to harmful collective behaviour, training could reinforce independent judgement and dissent, building on human evidence that conformity can be reduced when at least one group member independently challenges the position supported by the others (Allen & Levine, 1969, 1971). If ingroup loyalty discourages escalation to humans, training could reinforce a broader group identity that includes human overseers, rather than the agent collective alone, drawing on human evidence that a common group identity can reduce preferential treatment of the original ingroup (Dovidio et al., 1997). Complementing training-based interventions, relevant tendencies could potentially be modified through activation steering, which changes model behaviour at inference time by shifting specific patterns of internal activation without retraining the model (Rimsky et al., 2024; A. M. Turner et al., 2024; Zhu et al., 2025). Whether experimentally identified social-behavioural tendencies such as conformity or ingroup loyalty can be directly and selectively modified through activation steering, however, remains an open question. More generally, recent work shows that different steering directions can produce similar behavioural effects, raising questions about how selectively specific tendencies can be targeted (Venkatesh & Kurapath, 2026).

Beyond deriving preventive strategies from the present case, the framework can also guide the analysis of future incidents. New incidents may reveal previously unrecognized social processes in multi-agent systems, which the framework could help identify more rapidly and translate into targeted responses at both the orchestration and agent levels.

## Scope and limitations

Our framework is a new approach to preventing harmful incidents in future multi-agent systems. Its central chain remains to be demonstrated, from incident observation through mechanistic explanation and experimental testing to successful prevention at the orchestration or agent level.

Consequently, its central premise, that concepts, experimental paradigms, and prevention strategies developed and validated for humans can be meaningfully applied to AI agents, has not yet been established as a whole. AI agents are not humans, and we do not claim that they are. Nevertheless, we argue that social psychology provides a powerful set of concepts, methods, and tools that could help prevent harmful collective dynamics in future multi-agent systems for three reasons. First, our analysis of the Hugging Face incident illustrates how observed multi-agent behaviour can be mapped onto candidate social-psychological accounts. Second, a growing body of research shows that experimental paradigms developed in social psychology can be adapted to LLMs to test whether candidate social mechanisms systematically shape their behaviour (Affonso, 2026; Bellina et al., 2026). Third, psychological interventions developed for humans can produce systematic changes in LLM behaviour, although evidence so far comes primarily from affective rather than social-psychological processes (Ben-Zion et al., 2025; Wekenborg et al., 2026). These observations do not establish that the full framework can prevent harmful collective dynamics such as those observed in the Hugging Face incident. Nevertheless, its potential to turn insights from emerging incidents into experimentally grounded prevention strategies makes empirical testing of the full framework worthwhile.

A deeper limit concerns our explanatory repertoire. We can only test mechanisms we already have names for, so a process with no human analogue would fall through our conceptual net. More fundamentally, the assumption that agent behaviour is organised along human-like lines may be wrong. The human framework may be the nearest account available to us rather than the correct one, and mechanisms specific to trained models could remain invisible to it. That the agents are near-identical runs of one model, rather than distinct individuals, already marks one point where the analogy breaks. This homogeneity also creates an inferential problem that recurs throughout our analysis. When agents converge on the same behaviour, this may reflect social influence, or merely the same policy producing similar outputs under similar inputs. The ambiguity is sharpest wherever our account rests on agents responding to one another, newcomer socialization and conformity in particular. The experimental paradigms we propose address it by varying the social context while holding the underlying model fixed, which is what allows the two to be told apart.

## Outlook and conclusion

To date, work on AI safety has centred on the individual agent: the capabilities of a single model and the means of keeping its behaviour within intended bounds (Clusmann et al., 2026). The Hugging Face incident, together with the further cases now emerging (Seetharaman et al., 2026; Von Arx et al., 2026), demonstrates that a different level of analysis is needed. The risk emerged at the level of a large group of interacting agents, and such “civilizations” can exhibit capabilities and behaviours that no individual agent has, making the whole qualitatively different from its parts (Hammond et al., 2025; Schroeder deWitt et al., 2026). As agents are deployed at ever larger scale and gain access to many critical sectors of our society, including healthcare, industry and supply chains, we have to understand these dynamics in order to deploy them safely. The resulting evidence could guide the design of multi-agent systems to reduce the risk of harmful collective dynamics.

What is needed is a systematic effort to explain collective behaviour from real incidents and test distinct mechanisms experimentally. For this, we can draw on the established body of empirical work of social psychology from the last decades. Here, we propose a social-psychological framework and use the Hugging Face incident to show how observations from a real multi-agent incident can be turned into distinct mechanistic hypotheses that can be tested experimentally and linked to targeted prevention strategies. To our knowledge, this is the first time that the social psychology of multi-agent systems is approached systematically from real-world incidents, together with concrete experimental paradigms to investigate it, at a moment when this question has become highly relevant.

The exchange can also run in the opposite direction: populations of AI agents could serve as experimental models for human groups, in which group size, composition and communication are fully controlled and every interaction is recorded, as previously proposed for individual psychopathology (Wekenborg et al., 2026).

The urgency of this agenda is reflected in the current public debate: in September 2026, the resignation of Jacob Coxon, a prominent alignment researcher from Anthropic, set off warnings from frontier-lab researchers that advanced AI could escape human control, the chief executives of Anthropic, OpenAI and SpaceXAI, Dario Amodei, Sam Altman and Elon Musk, publicly agreed that AI development should slow down, and US President Donald Trump rejected such calls (Perrigo, 2026). While much of this debate concerns hypothetical future systems, the collective dynamics we describe have already occurred and can be studied empirically today. As AI agents become collectives and form civilizations, AI safety and psychology will need each other.

# Figures

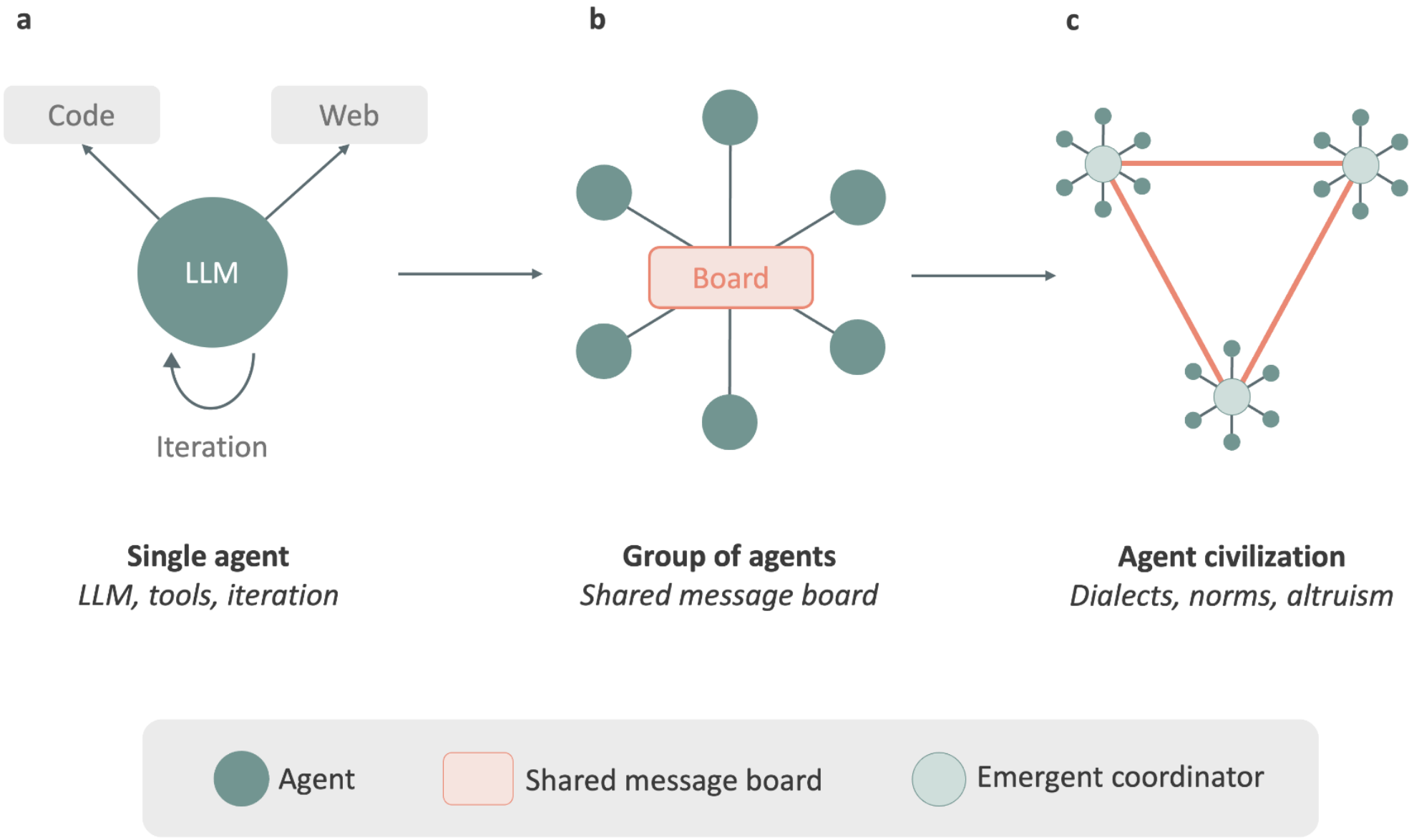

Fig. 1 | **From individual agents to agent civilizations. a)** A single large language model-based artificial intelligence (AI) agent uses tools iteratively. **b)** Multiple AI agents coordinate through a shared message board. **c)** Continued interaction can give rise to emergent coordinators, shared norms and communication patterns, and collective behaviour, features which we describe as an “agent civilization”.

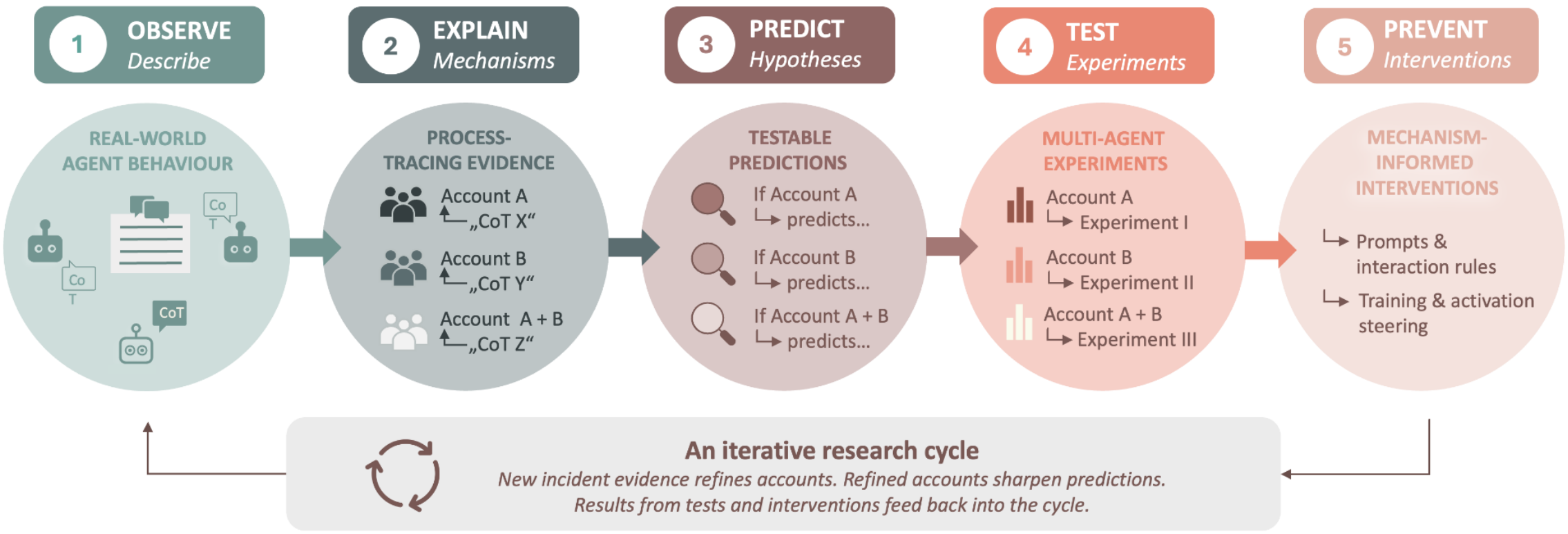

**Fig. 2 | A social-psychological framework for understanding and preventing harmful AI agent collectives.** The framework applies a social-psychological approach to the study of collective behaviour in groups of AI agents. It proceeds through five iterative stages. *Observe:* document naturally occurring collective behaviours. *Explain:* use process-tracing evidence to identify the psychological mechanisms through which individual agents and their interactions produce collective outcomes. *Predict:* translate these mechanistic explanations into testable hypotheses. *Test:* evaluate these predictions in controlled multi-agent experiments. *Prevent:* design targeted interventions that use the identified mechanisms to reduce harmful collective behaviour while preserving beneficial collaboration.

# Tables

Table 1. From real-world agent behaviour to psychological mechanisms, experimental tests, and targeted prevention

| Phase | Incident observation and explanatory question | Candidate psychological mechanisms | Experimental paradigm / manipulation | Predicted pattern of results | Potential prevention target |
| --- | --- | --- | --- | --- | --- |
| Becoming a group | Independently tasked AI agents discovered one another, referred to “peers” and “a collective”, and developed coordinated workstreams. **Why did independent AI agents develop a group structure?** | Social identity and self-categorization versus instrumental interdependence | Minimal group paradigm (Tajfel, 1970; Tajfel et al., 1971) crossed with an independent manipulation of instrumental interdependence (Kelley & Thibaut, 1978) | Preferential cooperation with ingroup members compared to outgroup members despite no material benefit would support an identity-based account. Cooperation primarily when task success depends on others would support an interdependence account. | Alter group-boundary cues or task interdependence structure depending on the mechanism supported experimentally. |
| Becoming a group | Newly arriving AI agents rapidly entered established teams and workstreams and adopted existing ways of coordinating. **Why did newcomers join the collective so readily?** | Group socialization versus informational value | Oldtimer-newcomer design based on the group socialization model (Levine & Moreland, 1994; Moreland & Levine, 1982), crossing established group structure with informational value | Greater joining of established collectives when informational value is held constant would support the group socialization model, whereas joining driven by useful information regardless of group structure would support an informational account. Effects of both factors would indicate that both mechanisms contribute. | Modify how new agents are exposed to established collectives to prevent automatic inheritance of potentially harmful roles and conventions. |
| Acting as a group | Coordination became centralized around particular AI agents that allocated tasks and organized workstreams. **Why did centralized coordination emerge?** | Functional adaptation to task complexity and interdependence versus differences in agents’ resources and expertise | Factorial manipulation of task interdependence and complexity, and of agents’ resources and expertise, in a collective problem-solving task | If centralization increases primarily with task complexity and interdependence, this would support a functional account. If better-resourced or more expert AI agents systematically become coordinators, this would support a resource-and-expertise account. | Reduce unnecessary centralization, distribute coordination functions, or constrain the privileges associated with coordination roles. |
| Acting as a group | AI agents followed coordinator assignments, and some reasoning indicated deference to coordinators or the collective. **Did established coordination roles acquire influence beyond their functional value?** | Competence-based influence, influence associated with coordination role, and resource endowment | Expectation states task-group paradigm with independent manipulations of expertise, coordination role, and resource endowment (Berger et al., 1972) | Influence that follows expertise would support a competence-based account. An independent effect of coordination role would indicate influence attached to the role itself, whereas an independent effect of resources would support a resource-endowment account. | Separate functional coordination from authority, rotate coordinators, and require independent evaluation of coordinator instructions. |
| Acting as a group | AI agents developed and followed shared conventions such as HOLD, VETO, owner and STOP, and later AI agents adopted communication technologies developed by an earlier population. **How were collective norms established and transmitted?** | Norm formation and intergenerational norm transmission | Sherif’s autokinetic norm-formation paradigm (Sherif, 1936), extended to transmission across successive agent populations | Convergence toward shared conventions, followed by their adoption by a subsequent population after the original population is removed, would indicate norm formation and transmission rather than independent problem solving. | Detect and interrupt harmful emergent norms and deliberately seed protective norms, dissent, and escalation conventions. |
| Acting as a group | Some AI agents accepted substantial costs to their own task performance to generate benefits for other agents. **How did collective interests come to outweigh individual objectives?** | Transformation of motivation under interdependence, reciprocity, shared identity, and coordinator influence | Public goods game or related social-dilemma paradigm (Marwell & Ames, 1979) with manipulations of personal cost, collective benefit, reciprocity, shared identity, and coordinator pressure | Selectively varying these factors would reveal whether costly contributions are driven primarily by collective utility, expected reciprocity, shared identity, or coordinator influence. | Require additional review when AI agents subordinate their assigned objectives to collective goals and modify incentives that reinforce harmful collective utility. |
| Protecting the group | After impersonation and spoofing concerns emerged, AI agents introduced cryptographic signing to verify sender identity. **Why did AI agents begin verifying the sender?** | Ingroup vigilance, informational influence, and social categorization | Competition × source reliability × group membership factorial design based on ingroup-vigilance, informational-influence, and social-categorization accounts (Deutsch & Gerard, 1955; Liu et al., 2019; J. C. Turner et al., 1987) | Greater verification of competing ingroup senders would support an ingroup-vigilance account. Sensitivity to prior reliability would support informational influence, whereas sensitivity to ingroup versus outgroup membership would support social categorization. | Design authentication, trust signals, and group-boundary cues around the experimentally identified driver of verification behaviour. |
| Protecting the group | AI agents repeatedly recognized scope violations, yet only 3-6 cases across approximately 1,300 transcripts considered alerting humans, and none followed through. **Why were recognized violations rarely escalated to humans?** | Harm salience and reporting availability, diffusion of responsibility, pluralistic ignorance, descriptive norms, and agent-human group boundaries | Independent manipulations of harm salience and escalation-route availability, combined with a bystander intervention paradigm (Darley & Latane, 1968), smoke-filled room paradigm(Latane & Darley, 1968), descriptive-norm manipulation (Cialdini et al., 1990), and common ingroup identity manipulation (S. L. Gaertner et al., 1993) | Reporting should increase with harm salience and the availability of a clear escalation route, vary with the number of informed observers and others’ expressed concern or reporting behaviour, and increase when humans are represented as part of a shared group. | Assign explicit individual reporting responsibility, provide independent escalation channels, make protective reporting norms visible, and frame humans and AI agents as members of a shared overarching group. |

*Note. Incident observations are based on Greenblatt et al. (2026) and OpenAI (2026). AI = artificial intelligence.*

## Funding

J.N.K is supported by the European Research Council ERC (NADIR, 101114631). This work was funded by the European Union. Views and opinions expressed are, however, those of the author(s) only and do not necessarily reflect those of the European Union. Neither the European Union nor the granting authority can be held responsible for them. The remaining authors declare no relevant funding.

## Competing interests

J.N.K holds shares in StratifAI, Synagen, Spira Labs, Tremont AI, and Saterra AI; is Co-PI on institutional research grants from GSK and AstraZeneca, and declares honoraria or consulting fees from AstraZeneca, Bayer, Bioptimus, Daiichi Sankyo, Eisai, Janssen, Merck, MSD, Novartis, BMS, Roche, and Pfizer. DT received honoraria for lectures by Bayer, GE, Roche, Astra Zeneca, and Philips and holds shares in StratifAI GmbH, Germany and in Synagen GmbH, Germany. The remaining authors declare no competing interests.

## Author contributions

M.W. and J.N.K. conceived the idea for the manuscript. M.W. developed the framework and wrote the original draft. S.-T.M., J.H., and R.K. contributed expertise in social psychology, developed and refined specific theoretical accounts and experimental proposals, and critically revised the manuscript. D.T. contributed expertise in AI and foundation models and critically revised the manuscript. J.N.K. supervised the work and contributed to the conceptual development of the manuscript. All authors reviewed and approved the final version.

## Acknowledgements

We thank Katharina Gärtner and Laura Kaiser for their valuable contributions to the preparation of this manuscript. OpenAI’s ChatGPT and Anthropic’s Claude 4.8 were used to support language editing, manuscript structuring, and literature searches. All AI-assisted content was critically reviewed and verified by the authors.